# Generative Diffusion Surrogate for Atomistic Cyclic Fracture at SiC–SiC Bonded Interfaces

Bryant Yuhao Liu, Shengfeng Yang[*]

Purdue University

## Graphical abstract

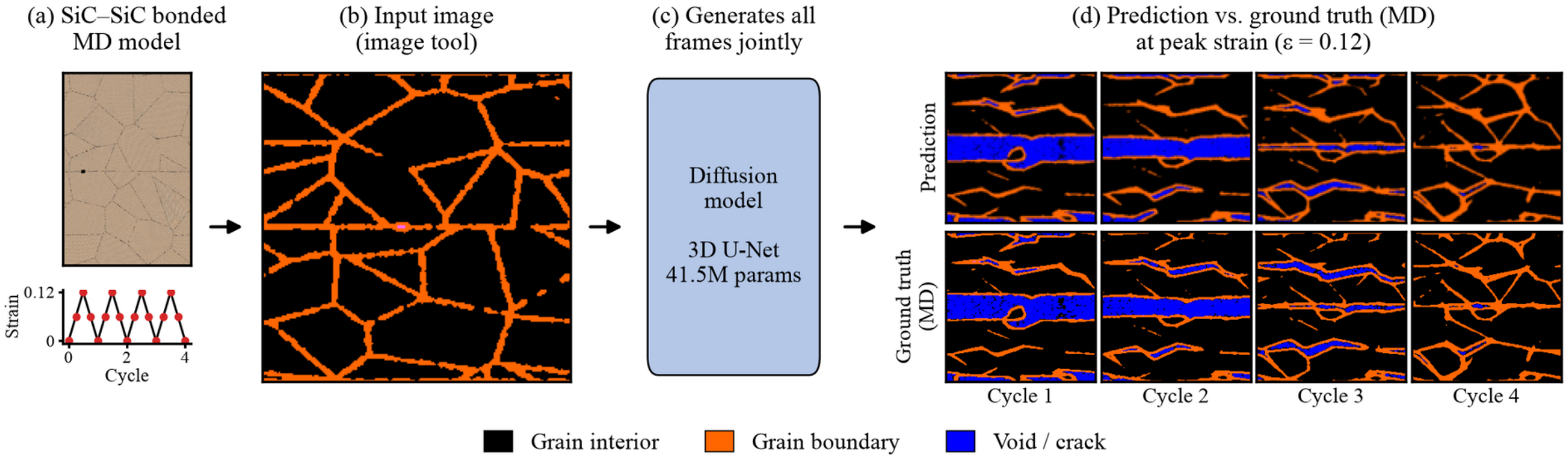

Graphical abstract: Overview of the framework. (a) Atomic model of a polycrystalline SiC–SiC bonded structure and the cyclic strain history; dots mark the 17 recorded frames. (b) Initial microstructure image of a test sample, produced by the image-processing tool and used as the input to the diffusion model; the color key is shown below the figure. (c) Microstructure-conditioned diffusion model that generates all frames jointly. (d) Predicted and ground truth (MD) frames at peak strain in each cycle for the same test sample.

## Abstract

Silicon carbide (SiC) bonding is critical to the fabrication of advanced power and high-temperature electronics, yet predicting fracture at bonded SiC–SiC interfaces under repeated loading remains prohibitively expensive with molecular dynamics (MD). We develop a diffusion-based generative machine learning framework that predicts atomic-scale crack evolution in polycrystalline SiC–SiC bonded structures under cyclic tensile loading, conditioned solely on an image of the initial microstructure. A dataset of 100 MD models, comprising 10 grain structures each with 10 void placements, was simulated over four loading cycles between 0 and 0.12 strain. An image-processing tool was developed to convert atomic configurations into images that distinguish grains, grain boundaries and cracks. Trained on these images, the diffusion model generates all 17 frames of the loading history in a single pass. On held-out test models, it reproduces the opening of interfacial cracks at peak strain, their closure upon unloading and the progressive broadening of grain boundary regions over successive cycles, with an overall mean structural similarity index (SSIM) of approximately 0.77 and a mean squared error (MSE) of approximately 0.023 relative to MD. Prediction error is largest at peak-strain frames, where crack opening is greatest. These results demonstrate that generative diffusion models can serve as a rapid surrogate for atomistic simulation when screening microstructures of bonded wide-bandgap semiconductor interfaces.

[*]Corresponding author. Email address: shengfengyang@purdue.edu (Shengfeng Yang)

# 1. Introduction

Silicon carbide (SiC) is a wide-bandgap semiconductor whose high breakdown field, high thermal conductivity and mechanical strength make it a leading material for power electronics, electric vehicles and aerospace systems [1-3]. Wafer-level SiC–SiC bonding enables the integration of SiC layers and substrates for high-voltage devices, and several direct bonding routes, including surface activated bonding and hydrophilic bonding, have been demonstrated [4, 5]. The resulting bonded interfaces can contain disordered or polycrystalline interfacial layers, voids and grain boundaries introduced during processing [4]. Under the repeated thermal and mechanical loads of manufacturing and operation, these defects can nucleate cracks at the bonded interface, compromising device integrity and reliability.

Predicting where and how such cracks form requires resolving atomic-scale mechanisms at grain boundaries, voids and the bonded interface. Continuum methods such as the finite element method lack this resolution. Molecular dynamics (MD) simulations have been used extensively to study deformation and fracture in SiC [6-10], but their computational cost limits the number of microstructures and loading cycles that can be explored, which is precisely what reliability screening requires.

Machine learning (ML) offers a pathway to overcome this barrier [11, 12]. ML models [13-15] have predicted material properties such as grain boundary energy [16, 17], including in SiC [17], segregation energy [18], full-field stress distributions [19-27] and fracture behavior [28-31]. Deep generative models have been applied to mechanical properties [32] and grain boundary network evolution [33], and diffusion-based generative models have emerged as powerful tools for predicting fracture [34-37]. Recently, we developed a microstructure-conditioned diffusion model that predicts atomic-scale crack propagation in aluminum nitride (AlN) under monotonic tension from the initial crack geometry alone [38].

However, these studies largely consider monotonic loading. To our knowledge, fracture in polycrystalline bonded interfaces under cyclic loading, where cracks repeatedly open and close and grain boundaries evolve from cycle to cycle, has not been addressed with generative models. In this work, we extend our diffusion framework [38] to polycrystalline SiC–SiC bonded structures containing voids, subjected to four tensile loading cycles. We construct an MD dataset spanning grain structures and void placements, develop an image-processing tool that converts atomic configurations into images separating grains, grain boundaries and cracks, and train a diffusion model to predict the full 17-frame loading history from the initial microstructure.

The graphical abstract summarizes the framework. MD simulations of SiC–SiC bonded models under four tensile loading cycles provide the ground truth; the image-processing tool converts each atomic configuration into an image of grains, grain boundaries and cracks; and the diffusion model, conditioned on the initial microstructure image, generates all 17 frames of the loading history, which are compared with MD.

## 2. Methodology

### 2.1 Atomistic models of SiC–SiC bonded structures

Atomic-scale models of SiC–SiC bonded structures were constructed to capture two structural features of real bonded interfaces: the distribution of voids and the distribution of grains. Each model was built by first generating two separate polycrystalline SiC structures and then bringing them into contact, forming a horizontal bonded interface at mid-height (Figure 1). The polycrystals were created by Voronoi tessellation, with grain centers placed randomly in the simulation box. Each grain was oriented so that its columnar axis was aligned with the thickness (z) direction, which allows the three-dimensional structure to be represented faithfully by a two-dimensional image for the ML model. The simulation box measured 440 Å in width, 640 Å in height and 70 Å in thickness, giving a polycrystalline structure of approximately 435,000 atoms. In total, 100 models were created: 10 distinct grain structures, each combined with 10 different void placements.

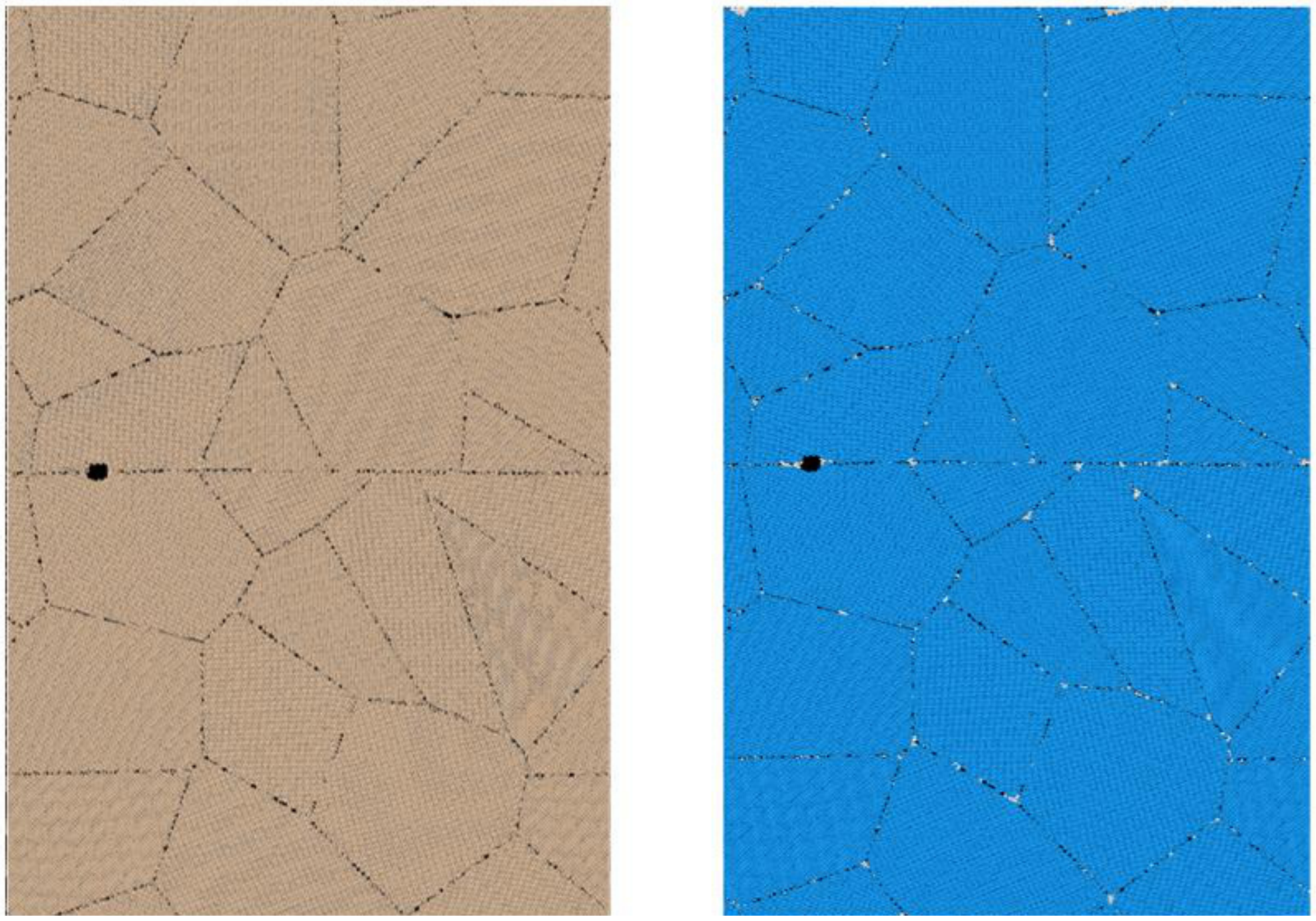

Figure 1: Atomic configuration of a representative SiC–SiC bonded model visualized in OVITO [39]. Left: raw atomic configuration showing columnar grains, grain boundaries, a void (black) and the horizontal bonded interface. Right: the same configuration colored by diamond-structure identification [40], in which atoms in grain interiors (blue) are distinguished from disordered atoms at grain boundaries and the interface.

## 2.2 Molecular dynamics simulations under cyclic loading

MD simulations were performed with the analytical bond-order potential of Erhart and Albe [41], which uses the Tersoff functional form [42] and was fitted to describe silicon, carbon and silicon carbide. The Si-I parameter set recommended for SiC simulations was used (LAMMPS pair_style tersoff, parameter file 2005_SiC_I.tersoff from the NIST Interatomic Potentials Repository). Simulations were executed in LAMMPS [43] with periodic boundary conditions in all three directions and a time step of 1 fs. Each model was first relaxed to obtain a stable atomic structure. Cyclic tensile loading was then applied along the vertical (y) direction, normal to the bonded interface, by deforming the simulation box at an engineering strain rate of $1 \times 10^{10}$ $s^{-1}$, while an NPT ensemble held the temperature at 300 K and the lateral (x and z) stresses at zero. Each cycle loaded the model from 0 to 0.12 strain over 12,000 time steps and unloaded it back to 0 over the next 12,000 steps, and four cycles were applied. These mechanical strain cycles are used to model the cyclic loading that bonded SiC–SiC structures experience under repeated temperature changes during manufacturing and device operation, when thermal expansion and contraction of the bonded structure and its surroundings repeatedly stretch and relax the interface. Because the simulation temperature is held at 300 K, the effect of temperature change enters only through the imposed strain history. Strain was computed as $\varepsilon = (L_y - L_0)/L_0$, where $L_0$ is the box length after relaxation. Atomic configurations were recorded at four points in each cycle: halfway through tension ($\varepsilon = 0.06$), peak tension ($\varepsilon = 0.12$), halfway through unloading ($\varepsilon = 0.06$) and fully unloaded ($\varepsilon = 0$). Together with the initial configuration, each simulation therefore yields 17 frames. Atomic configurations were visualized with OVITO [39]. Figure 2 shows a representative sequence: a crack opens along the bonded interface at peak strain, closes on unloading and reopens in later cycles.

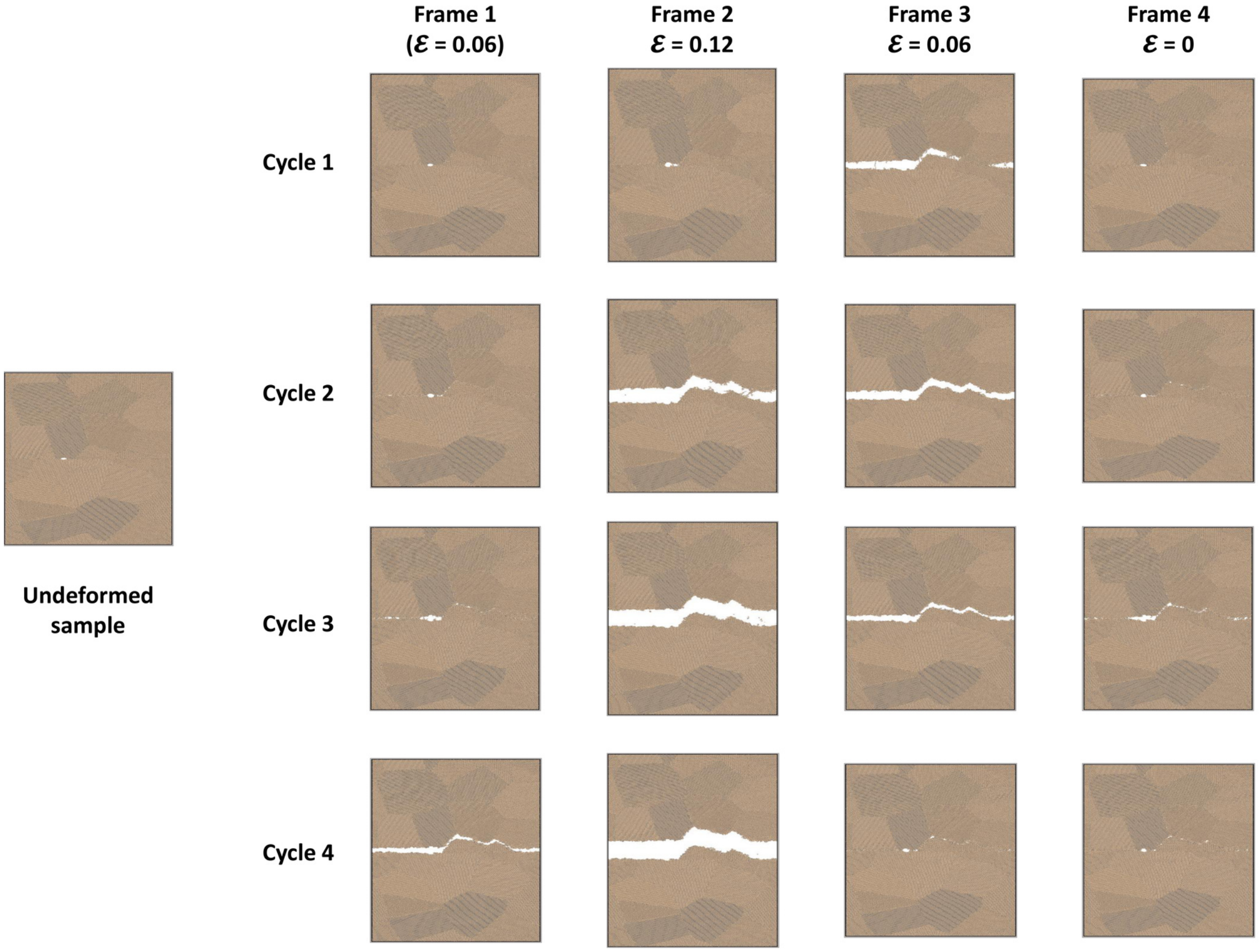

Figure 2: Atomic configurations from MD simulations of a SiC–SiC bonded model under four tensile loading cycles. Each row is one cycle and each column is one recorded frame ($\varepsilon$ = 0.06, 0.12, 0.06 and 0). The undeformed sample is shown at left. Cracks (white) open along the bonded interface at peak strain and partially close upon unloading. Shapes are distorted for visualization.

## 2.3 Image processing of atomic configurations

A Python-based preprocessing tool was developed to convert the atomic configurations written by LAMMPS in extended CFG format into structured two-dimensional images suitable for both human inspection and ML training. Two quantities are required from the MD simulation: the fractional atomic coordinates and the per-atom Voronoi volume. The latter is computed in LAMMPS with the compute voronoi/atom command, which is based on the Voro++ library [44], and is written to each dump file (c_voro[1]). For unrelaxed models, the communication cutoff is increased (comm_modify cutoff 6.0) so that the Voronoi cells of all atoms are computed correctly.

The tool projects the three-dimensional atomic positions onto a two-dimensional grid of 192 × 192 bins; the bin size is configurable. Because the simulation cell is rectangular (440 Å × 640 Å), the projection is rescaled automatically to a square grid. For each time step, the tool produces a two-channel array. Channel 0 is a grain boundary map that quantifies the mixing of grains within each bin. It is obtained by counting the number of distinct Voronoi volume values among the atoms in the bin: atoms in a crystalline grain interior share nearly identical Voronoi volumes, whereas atoms in distorted grain boundary regions, where atoms from different grains meet, take many distinct values. Bins containing atoms from multiple grains therefore receive higher scores, which allows the model to learn how grain boundary topology influences crack behavior. Channel 1 is a binary void and crack map that marks bins with no atomic occupancy and thus directly captures crack geometry and void distribution. Because the grain boundary criterion depends only on local atomic disorder, it remains valid as grain boundaries migrate and broaden during cyclic loading, and the tool is not specific to SiC; it can be applied to other polycrystalline materials without modification.

Two post-processing steps improve data quality. Optional Gaussian smoothing is applied to the grain boundary channel to reduce pixel-level noise at boundary edges, and Otsu thresholding [45] is then used to select the threshold that separates grain boundary from grain interior automatically, suppressing noise and sharpening boundary detection without a manually tuned cutoff. The two channels are finally combined into a color image (black: grain interior; orange: grain boundary; blue: crack or void); these color images serve as both the input and the target images for the diffusion model. For each time step the tool also writes a three-panel diagnostic image, showing the two channel maps and the color overlay, for rapid visual quality checks, and it processes all time steps of a simulation sequentially to build labeled image datasets from large-scale atomistic simulations.

Figure 3 compares the tool output with OVITO visualizations for two models at the same time step (78,000, during the fourth loading cycle). In a relatively undeformed model (Figure 3a–e), the grain boundary channel reproduces the grain network identified by diamond structure identification, including the horizontal bonded interface, and the void channel isolates the single initial void. In a heavily deformed model (Figure 3f–j), the tool captures the broadened, disordered grain boundary regions and separates the open cracks from the surrounding material.

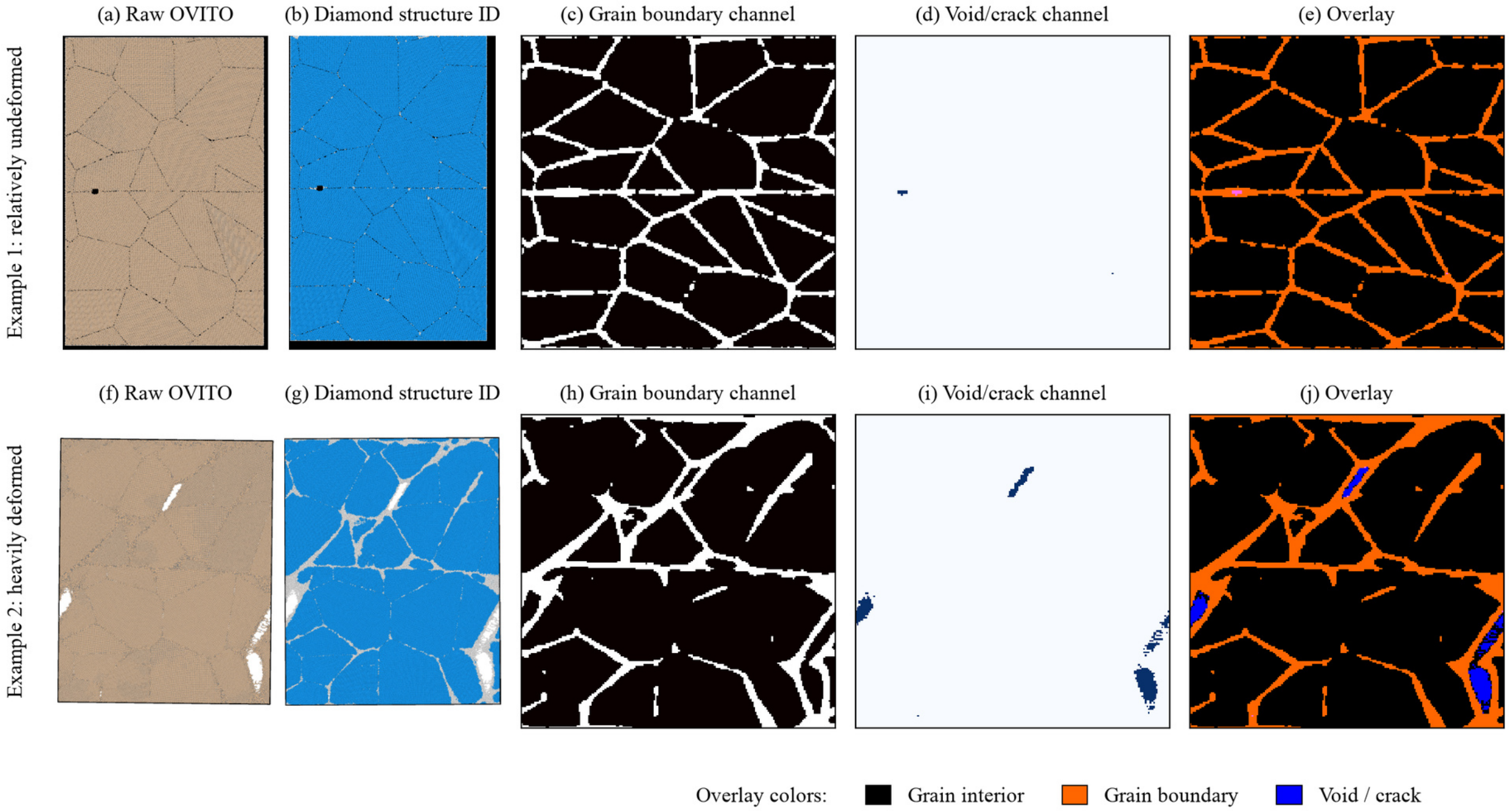

Figure 3: Image-processing tool applied to two models at time step 78,000. Example 1 (a–e): relatively undeformed model (model 2). Example 2 (f–j): heavily deformed model (model 5). (a, f) Atomic configurations in OVITO. (b, g) Diamond structure identification in OVITO (blue: cubic diamond structure; gray/white: non-diamond atoms at grain boundaries and crack surfaces). (c, h) Grain boundary channel (white: grain boundary; black: grain interior). (d, i) Void and crack channel (dark blue: crack or void). (e, j) Color overlay used for ML training; the color key is shown below the figure.

## 2.4 Diffusion-based machine learning model

We employed the microstructure-conditioned diffusion model developed in our previous work [38], which builds on prior diffusion models [34, 46-50]. The model represents crack evolution as a sequence of images and uses a three-dimensional U-Net [51, 52] backbone with 41.5 million parameters, as in video diffusion models [50], to generate consecutive frames jointly, so that crack nucleation, opening and closure are predicted together rather than frame by frame. Temporal consistency across frames is maintained by three-dimensional convolutional blocks.

Instead of text conditioning, the model is conditioned on the image of the initial microstructure, which steers the denoising process according to the grain and void geometry.

Diffusion models generate data through two processes. In the forward process, Gaussian noise is progressively added to training images; in the learned reverse process, a neural network denoises random noise step by step to reconstruct realistic outputs. The network is trained to predict the noise at intermediate steps, which allows it to capture complex data distributions. The model follows the elucidated diffusion model (EDM) formulation [48] and adopts a cascaded design [49], in which a base U-Net generates frames at $96 \times 96$ resolution and a second U-Net is available for super-resolution to $192 \times 192$. As in our previous work [38], the model is trained on structural images alone, without auxiliary atomic-scale fields such as potential energy [34] or stress [37], which reduces training cost and makes the framework applicable in principle to images from experimental microscopy.

Figure 4 illustrates the training and inference workflow. During training, ground truth frames from the MD simulations undergo forward diffusion, while the initial microstructure is encoded into an embedding. The U-Net learns to predict the added noise, conditioned on the embedding and the noise level, through an L2 loss over all frames. The network was optimized with Adam [53] using an initial learning rate of $1 \times 10^{-4}$ and a batch size of 2. The 100 MD models were split 90% for training and 10% for testing, so that 10 models, each a combination of grain structure and void placement, were held out from training.

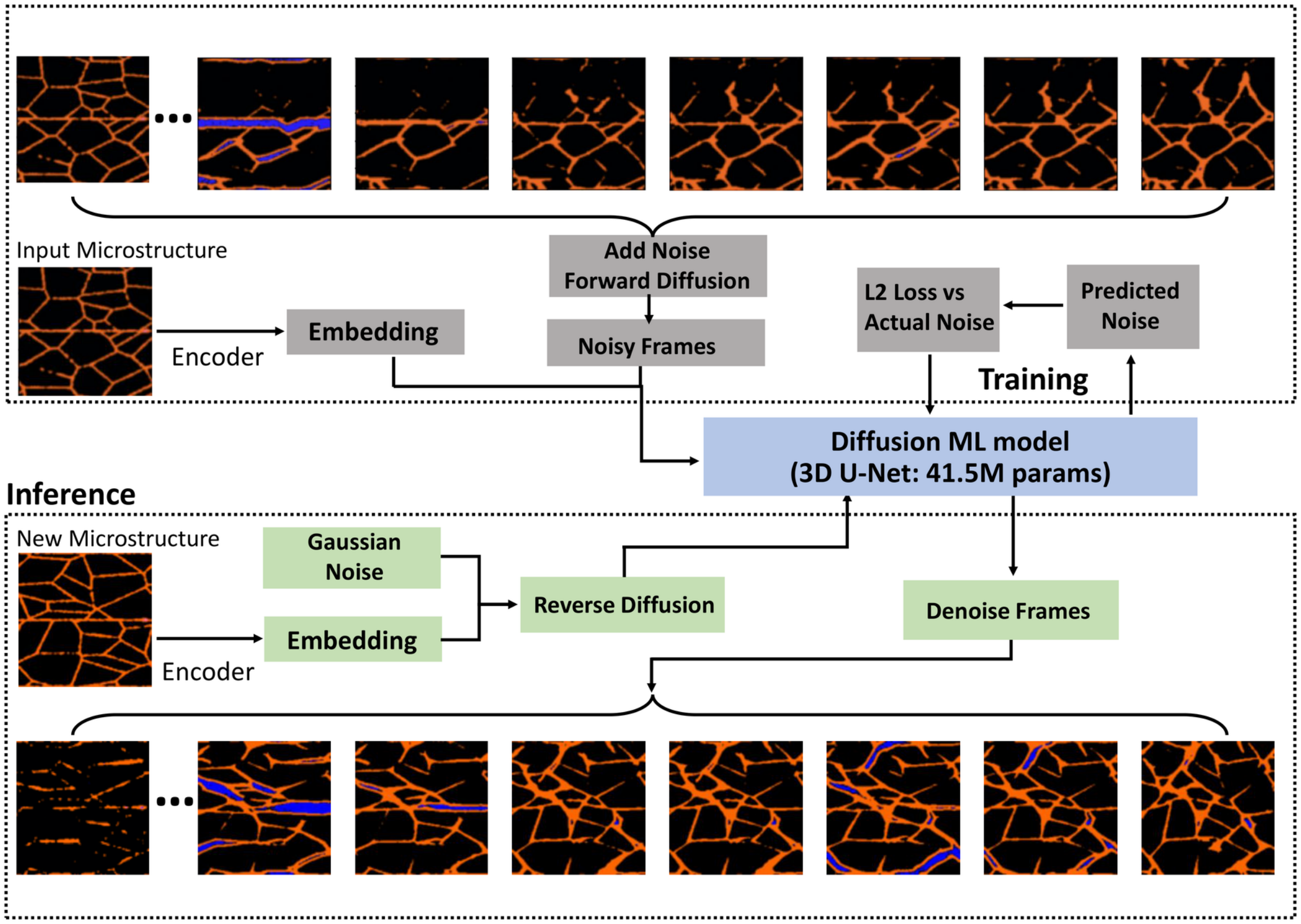

Figure 4: Training and inference workflow of the diffusion model for cyclic fracture prediction. During training (top), MD frames undergo forward diffusion while the 3D U-Net (41.5M parameters) learns to predict the added noise from microstructure-conditioned inputs. During inference (bottom), the trained model reverses the diffusion from Gaussian noise to generate the frames of the loading history, guided solely by a new microstructure.

At inference, the model generates the full 17-frame sequence from a single microstructure image. The image is resized to 96 × 96, converted to a three-channel tensor with values in [0, 1], and replicated along the temporal axis so that every frame receives the same conditioning input. Frames are generated jointly by EDM stochastic sampling with 10 sampling steps, a stochasticity parameter $S_{churn}$ of 80 and a classifier-free guidance [54] scale of 1.0, using exponential-moving-average weights. Only the base stage is sampled, so all predictions reported here are at 96 × 96 resolution; the output is clamped to [0, 1].

## 2.5 Evaluation metrics

Predicted frames were compared with MD ground truth frames of the same sample and frame index using four pixel-level metrics: mean squared error (MSE), mean absolute error (MAE), peak signal-to-noise ratio (PSNR) and the structural similarity index (SSIM) [55]. Images were loaded as RGB and scaled to [0, 1], and metrics were computed over all pixels and channels with a data range of 1.0. Ground truth frames were resized to the prediction resolution by nearest-neighbor interpolation. PSNR was computed as $10 \log_{10}(1/\mathrm{MSE})$. SSIM followed the standard formulation with stabilizing constants $C_1 = (0.01)^2$ and $C_2 = (0.03)^2$, but used a $7 \times 7$ uniform window rather than a Gaussian window to estimate local means, variances and covariance; it was computed per channel, averaged over the image and then over channels. Metrics were computed per frame and aggregated into per-sample and overall means and standard deviations, with overall statistics taken over frames.

## 3. Results and Discussion

### 3.1 Prediction of crack evolution over loading cycles

Figures 5 and 6 compare the diffusion model predictions with the MD ground truth for two test models, samples 100 and 85, neither of which was used in training. Each figure shows the input microstructure and all 16 loading frames of the four cycles.

For sample 100 (Figure 5), the model captures the cyclic character of the response. At peak strain in each cycle, cracks open along the bonded interface and along grain boundaries roughly parallel to it, and on unloading to $\varepsilon = 0$ these cracks close, in agreement with MD. The model also reproduces a slower, cumulative change: the grain boundary regions identified by the image tool broaden from cycle 1 to cycle 4, and in cycle 4 cracks appear along inclined grain boundaries rather than at the interface. The main discrepancy concerns the location of the dominant crack in cycle 2. In MD, the widest crack at peak strain forms along the bonded interface, whereas the prediction places a narrower interfacial crack together with a crack near the bottom of the domain.

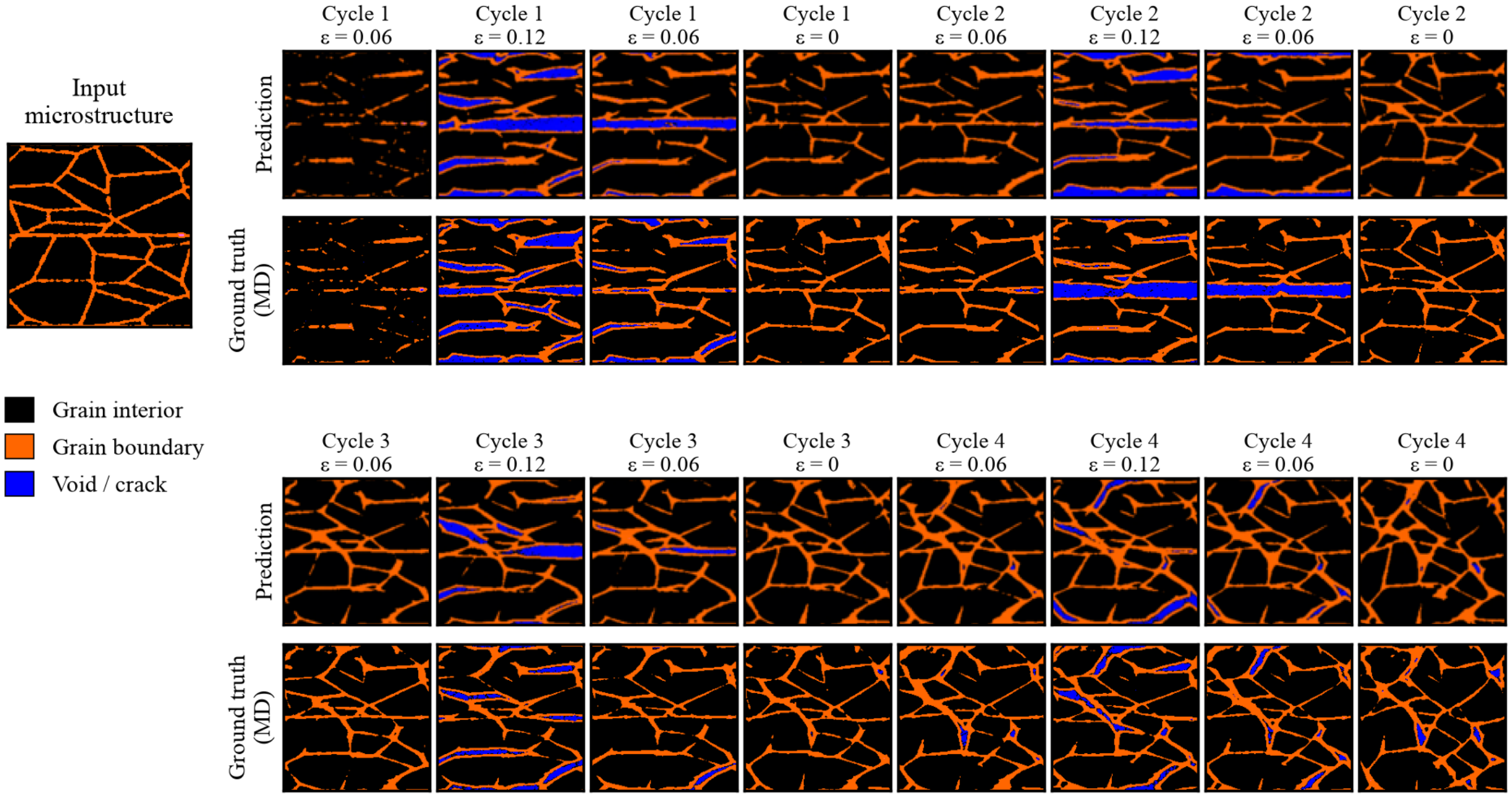

Figure 5: Diffusion model predictions versus MD ground truth for test sample 100 over four loading cycles. Rows alternate between prediction and ground truth (MD); columns give the cycle and applied strain. The color key is shown at left.

Sample 85 (Figure 6) shows close agreement throughout. In cycle 1, both the prediction and MD show a wide crack opening along the full length of the bonded interface at peak strain, including the curved crack path around a grain near the interface center, followed by closure on unloading. The model also predicts the narrower interfacial crack in cycle 2 and the shift of cracking toward grain boundaries above and below the interface in cycle 3. Small cracks along individual grain boundaries in cycle 4 are reproduced at the correct locations.

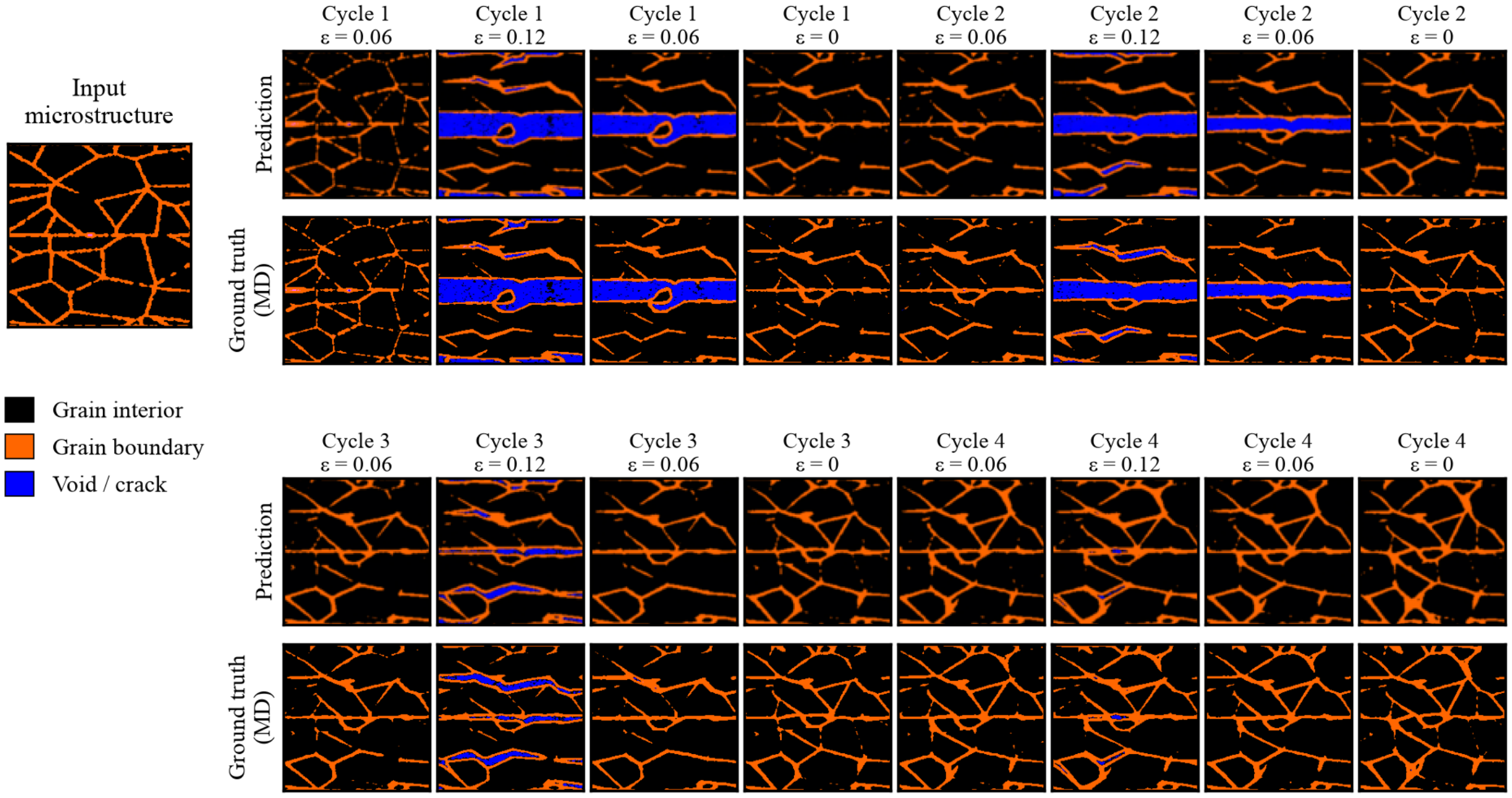

Figure 6: Diffusion model predictions versus MD ground truth for test sample 85 over four loading cycles. Rows alternate between prediction and ground truth (MD); columns give the cycle and applied strain. The color key is shown at left.

## 3.2 Quantitative accuracy

Table 1 summarizes the metrics over all test frames. The model achieves an overall MSE of 0.023, an MAE of 0.047, a PSNR of 17.3 dB and an SSIM of 0.77.

Table 1: Overall prediction metrics on the test set (mean ± standard deviation over frames).

| **Metric** | **Value** |
| --- | --- |
| MSE | 0.023 ± 0.019 |
| MAE | 0.047 ± 0.024 |
| PSNR (dB) | 17.3 ± 2.9 |
| SSIM | 0.77 ± 0.10 |

Figure 7 resolves the metrics by frame and reveals a clear dependence on the loading state. Accuracy is highest for the initial frame and the first cycle (SSIM above 0.8). It is lowest at the peak-strain frames of cycles 2 and 3 (frames 6 and 10), where SSIM falls to approximately 0.65 and MSE rises to approximately 0.05, with the largest spread across samples. These are the frames with the widest crack openings, so small errors in the position or width of a crack produce large pixel-level differences. Unloaded frames, in which cracks have closed, are predicted more accurately. Accuracy also decreases gradually over the cycles, consistent with the accumulating grain boundary changes that make later frames more varied across microstructures.

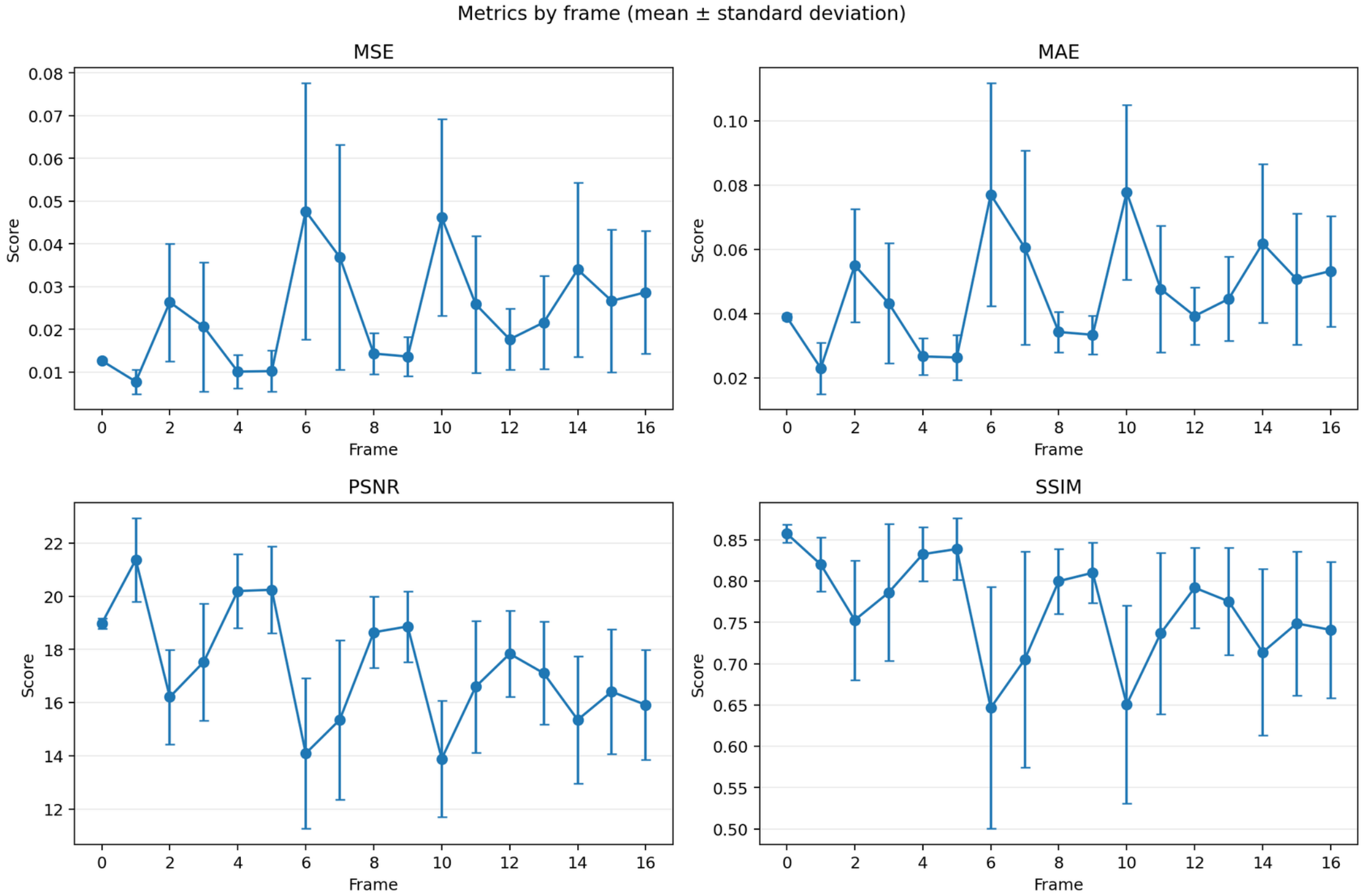

Figure 7: Prediction metrics by frame (mean ± standard deviation over test samples). Frame 0 is the initial microstructure; frames 1–16 correspond to the four loading cycles, with peak strain at frames 2, 6, 10 and 14.

## 3.3 Limitations

The present model was trained on 100 MD simulations, a small dataset compared with the 1,000 samples used for AlN [38], where a model trained on 100 samples deviated more from the MD crack paths than models trained on 500 or 1,000 samples; a larger set of grain structures and void configurations is expected to improve the prediction of dominant crack locations, as seen in sample 100. Predictions are generated at $96 \times 96$ resolution, which limits the resolution of thin cracks; sampling the super-resolution stage is a natural next step. Finally, the model was trained for a single material, loading amplitude and number of cycles, and its transfer to other conditions has not yet been tested.

# 4. Conclusion

This study develops a diffusion-based generative framework for predicting atomic-scale fracture in polycrystalline SiC–SiC bonded structures under cyclic tensile loading. A dataset of 100 MD simulations covering 10 grain structures and 10 void placements was generated, and an image-processing tool was developed that converts large atomic configuration files into images separating grains, grain boundaries and cracks, usable by both human readers and ML models.

Conditioned only on the initial microstructure, the diffusion model generates the full 17-frame loading history in a single pass and reproduces the opening of interfacial cracks at peak strain, their closure upon unloading and the progressive evolution of grain boundaries over four cycles, with an overall SSIM of approximately 0.77 against MD on held-out test models.

Prediction errors are concentrated at peak-strain frames and in the placement of the dominant crack, pointing to larger datasets and higher output resolution as priorities. By replacing costly cyclic MD simulations with rapid image generation, the framework offers a means to screen candidate microstructures for bonded wide-bandgap semiconductor interfaces and to evaluate their structural reliability. Future work will extend the approach to other materials and loading conditions and to experimental microscopy images.

## Acknowledgements

This work was supported by the National Science Foundation under Award Number CMMI-2436919.

## Conflict of Interest

The authors have no conflicts to disclose.